\PassOptionsToPackage{unicode}{hyperref}
\PassOptionsToPackage{hyphens}{url}
\PassOptionsToPackage{dvipsnames,svgnames,x11names}{xcolor}
\documentclass[
  11pt,
  a4paper,
  DIV=11,
  numbers=noendperiod]{scrartcl}
\usepackage{xcolor}
\usepackage[margin=2.2cm]{geometry}
\usepackage{amsmath,amssymb}
\usepackage{iftex}
\ifPDFTeX
  \usepackage[T1]{fontenc}
  \usepackage[utf8]{inputenc}
  \usepackage{textcomp} % provide euro and other symbols
\else % if luatex or xetex
  \usepackage{unicode-math} % this also loads fontspec
  \defaultfontfeatures{Scale=MatchLowercase}
  \defaultfontfeatures[\rmfamily]{Ligatures=TeX,Scale=1}
\fi
\usepackage{lmodern}
\ifPDFTeX\else
\fi
\IfFileExists{upquote.sty}{\usepackage{upquote}}{}
\IfFileExists{microtype.sty}{% use microtype if available
  \usepackage[]{microtype}
  \UseMicrotypeSet[protrusion]{basicmath} % disable protrusion for tt fonts
}{}
\makeatletter
\@ifundefined{KOMAClassName}{% if non-KOMA class
  \IfFileExists{parskip.sty}{%
    \usepackage{parskip}
  }{% else
    \setlength{\parindent}{0pt}
    \setlength{\parskip}{6pt plus 2pt minus 1pt}}
}{% if KOMA class
  \KOMAoptions{parskip=half}}
\makeatother
\makeatletter
\ifx\paragraph\undefined\else
  \let\oldparagraph\paragraph
  \renewcommand{\paragraph}{
    \@ifstar
      \xxxParagraphStar
      \xxxParagraphNoStar
  }
  \newcommand{\xxxParagraphStar}[1]{\oldparagraph*{#1}\mbox{}}
  \newcommand{\xxxParagraphNoStar}[1]{\oldparagraph{#1}\mbox{}}
\fi
\ifx\subparagraph\undefined\else
  \let\oldsubparagraph\subparagraph
  \renewcommand{\subparagraph}{
    \@ifstar
      \xxxSubParagraphStar
      \xxxSubParagraphNoStar
  }
  \newcommand{\xxxSubParagraphStar}[1]{\oldsubparagraph*{#1}\mbox{}}
  \newcommand{\xxxSubParagraphNoStar}[1]{\oldsubparagraph{#1}\mbox{}}
\fi
\makeatother

\usepackage{longtable,booktabs,array}
\usepackage{calc} % for calculating minipage widths
\usepackage{etoolbox}
\makeatletter
\patchcmd\longtable{\par}{\if@noskipsec\mbox{}\fi\par}{}{}
\makeatother
\IfFileExists{footnotehyper.sty}{\usepackage{footnotehyper}}{\usepackage{footnote}}
\makesavenoteenv{longtable}
\usepackage{graphicx}
\makeatletter
\newsavebox\pandoc@box
\newcommand*\pandocbounded[1]{% scales image to fit in text height/width
  \sbox\pandoc@box{#1}%
  \Gscale@div\@tempa{\textheight}{\dimexpr\ht\pandoc@box+\dp\pandoc@box\relax}%
  \Gscale@div\@tempb{\linewidth}{\wd\pandoc@box}%
  \ifdim\@tempb\p@<\@tempa\p@\let\@tempa\@tempb\fi% select the smaller of both
  \ifdim\@tempa\p@<\p@\scalebox{\@tempa}{\usebox\pandoc@box}%
  \else\usebox{\pandoc@box}%
  \fi%
}
\def\fps@figure{htbp}
\makeatother

\NewDocumentCommand\citeproctext{}{}
\NewDocumentCommand\citeproc{mm}{%
  \begingroup\def\citeproctext{#2}\cite{#1}\endgroup}
\makeatletter
 \let\@cite@ofmt\@firstofone
 \def\@biblabel#1{}
 \def\@cite#1#2{{#1\if@tempswa , #2\fi}}
\makeatother
\newlength{\cslhangindent}
\newlength{\csllabelwidth}
\newenvironment{CSLReferences}[2] % #1 hanging-indent, #2 entry-spacing
 {\begin{list}{}{%
  \setlength{\itemindent}{0pt}
  \setlength{\leftmargin}{0pt}
  \setlength{\parsep}{0pt}
  \ifodd #1
   \setlength{\leftmargin}{\cslhangindent}
   \setlength{\itemindent}{-1\cslhangindent}
  \fi
  \setlength{\itemsep}{#2\baselineskip}}}
 {\end{list}}
\usepackage{calc}

\providecommand{\tightlist}{%
  \setlength{\itemsep}{0pt}\setlength{\parskip}{0pt}}

\KOMAoptions{abstract=true}
\AtBeginDocument{%
  \counterwithout{proposition}{section}%
  \counterwithout{theorem}{section}%
  \counterwithout{corollary}{section}%
  \counterwithout{lemma}{section}%
}
\KOMAoption{captions}{tableheading}
\makeatletter
\@ifpackageloaded{caption}{}{\usepackage{caption}}
\AtBeginDocument{%
\ifdefined\contentsname
  \renewcommand*\contentsname{Table of contents}
\else
  \newcommand\contentsname{Table of contents}
\fi
\ifdefined\listfigurename
  \renewcommand*\listfigurename{List of Figures}
\else
  \newcommand\listfigurename{List of Figures}
\fi
\ifdefined\listtablename
  \renewcommand*\listtablename{List of Tables}
\else
  \newcommand\listtablename{List of Tables}
\fi
\ifdefined\figurename
  \renewcommand*\figurename{Figure}
\else
  \newcommand\figurename{Figure}
\fi
\ifdefined\tablename
  \renewcommand*\tablename{Table}
\else
  \newcommand\tablename{Table}
\fi
}
\@ifpackageloaded{float}{}{\usepackage{float}}
\floatstyle{ruled}
\@ifundefined{c@chapter}{\newfloat{codelisting}{h}{lop}}{\newfloat{codelisting}{h}{lop}[chapter]}
\floatname{codelisting}{Listing}

\usepackage{amsthm}
\theoremstyle{plain}
\newtheorem{corollary}{Corollary}[section]
\theoremstyle{plain}
\newtheorem{proposition}{Proposition}[section]
\theoremstyle{plain}
\newtheorem{lemma}{Lemma}[section]
\theoremstyle{plain}
\newtheorem{theorem}{Theorem}[section]
\theoremstyle{remark}
\AtBeginDocument{}

\makeatother
\makeatletter
\@ifpackageloaded{caption}{}{\usepackage{caption}}
\@ifpackageloaded{subcaption}{}{\usepackage{subcaption}}
\makeatother
\usepackage{bookmark}
\IfFileExists{xurl.sty}{\usepackage{xurl}}{} % add URL line breaks if available
\makeatletter
\@ifundefined{xmpquote}{}{}
\makeatother
\hypersetup{
  pdftitle={The fuzzy core and lifted pricing of~defaultable~insurance},
  pdfauthor={Stephen J. Mildenhall},
  colorlinks=true,
  linkcolor={MidnightBlue},
  filecolor={Maroon},
  citecolor={MidnightBlue},
  urlcolor={MidnightBlue},
  pdfcreator={LaTeX via pandoc}}

\title{The fuzzy core and lifted pricing of~defaultable~insurance}
\author{Stephen J. Mildenhall}
\date{2026-12-16}
\newcommand{\eqnumber}[1]{\eqno\hbox{\refstepcounter{equation}\label{#1}(\theequation)}}
\begin{document}
\maketitle
\begin{abstract}
When an insurer may default, each coalition of policyholders requires a
premium saving sufficient to insure its share of the shortfall. Artzner,
Coculescu, and Delbaen bound the fuzzy core of the resulting cost game.
We prove that their lower bound is exact. Under equal priority a price
belongs to the fuzzy core if and only if it values recoveries under a
probability measure supporting the unlimited aggregate loss. On a fixed
book the same representation characterizes premiums that extend to every
finite subdivision. For any measure supporting the capped loss, the
first layer maximizes the excess cost of full protection among claims
bounded by the insurer's assets. This maximum is zero exactly when the
measure also supports the unlimited loss. When the cap merges distinct
losses, linear and lifted prices agree for every measurable share
exactly when the distortion is linear from zero to the probability of
reaching the cap. Both rules can give equilibria on a fixed book. In our
example, splitting one policy eliminates the linear equilibrium.
\end{abstract}

\textbf{Keywords.} Insurer default, fuzzy core, equal priority,
distortion risk measures, natural allocation.

\section{Introduction}\label{sec-intro}

Artzner et al. (\citeproc{ref-Artzner2026}{2026}) (ACD) compare two ways
for a coalition of policyholders to obtain full protection. It can buy
default-free insurance on its combined claims, or it can buy cover from
a company with finite assets and separately insure the shortfall. The
premium saving must cover the cost of the shortfall insurance. The
company seeks to collect the largest total premium consistent with every
coalition's participation.

Let $X$ be the unlimited aggregate loss, $a>0$ the assets,
$Y=X\wedge a$ the payment, and $\rho$ the price of default-free
cover. A \textbf{fuzzy coalition} takes a measurable share
$0\le\lambda\le1$ of $X$. Its share can vary from state to state. It
receives $\lambda Y$ and retains $\lambda(X-Y)$. These amounts add
up to the claim in every state, yet insuring them separately can cost
more than insuring the whole claim. The most the coalition will pay the
company is $\Gamma(\lambda):=\rho(\lambda X)-\rho(\lambda(X-Y))$.

An additive price measure $\mu$ charges the coalition
$\mu(\lambda):=\int\lambda\,d\mu$. The \textbf{fuzzy core}
$\widetilde{\mathcal C}(\Gamma)$ consists of the price measures
$\mu$ that collect $\mu(1)=\rho(Y)$ in total and satisfy
$\mu(\lambda)\le\Gamma(\lambda)$ for every share $\lambda$.

Write $\mathsf QW$ for expectation under $\mathsf Q$. Following ACD,
$Y\cdot\mathsf Q$ denotes the measure with density $Y$ relative to
$\mathsf Q$, so $(Y\cdot\mathsf Q)(\lambda)=\mathsf Q(\lambda Y)$. A
\textbf{contact} for $X$ is a probability measure $\mathsf Q$
satisfying $\mathsf QX=\rho(X)$ and $\mathsf QW\le\rho(W)$ for every
loss $W$. Write $\nabla\rho(X)$ for the set of contacts.

ACD, Theorem 5.6, give lower and upper bounds on the fuzzy core using
contacts for $X$ and $Y$, respectively. Our main result,
Theorem~\ref{thm-core}, gives equality at the lower bound,
$$
\widetilde{\mathcal C}(\Gamma)=(X\wedge a)\cdot\nabla\rho(X)
=\{Y\cdot\mathsf Q:\mathsf Q\in\nabla\rho(X)\}.
\eqnumber{eq-core}
$$ Among contacts for $Y$, it suffices to test the fuzzy
coalition whose claim is $X\wedge a$. Its shortfall increases strictly
with $X$ above $a$, where the aggregate payment is constant. For any
policy limit up to the insurer's assets, the first layer of that size
incurs the largest overcharge among all promises subject to the limit.
The overcharge is the amount by which the premium plus the cost of
shortfall cover exceeds the outside quote for full protection.

Theorem~\ref{thm-book} concerns a specified book of policies. Some
equilibrium premiums for the book cannot be obtained from a contact for
$X$. We prove that the premiums that can be so obtained are precisely
those that can be preserved when each policy is subdivided in any way.
Equivalently, it suffices to test fractional participation arbitrarily
close to full participation. The insurer may price the pieces afresh
after each subdivision, subject to preserving the original premium of
each policy.

In \emph{Pricing Insurance Risk} (PIR), Mildenhall and Major
(\citeproc{ref-Mildenhall2022a}{2022, p. 350}) trace the name
\emph{natural allocation} to Delbaen (\citeproc{ref-Delbaen2000}{2000,
p. 33}), who calls it ``very natural'' to average each unit's losses
over the tail of the aggregate loss distribution. With limited assets,
PIR distinguishes two ways to price the same recoveries. The linear rule
ranks states by $Y$ and uses physical probabilities within ties. The
lifted rule ranks them by $X$. PIR (pp.~358, 420) favors the lift
because it preserves information about the size of the default, but
leaves the choice open.

ACD's Theorem 3.4 explains what the lift achieves for policyholders.
Under either rule a coalition pays at most $\rho(\lambda Y)$ for its
recovery, as no-undercut requires (PIR, pp.~386--387). What the
coalition wants to insure, however, is $\lambda X$. Under the lifted
rule every coalition saves enough on its premium to insure its share of
the shortfall. The insurer collects $\rho(Y)$ and the resulting
equilibrium is stable. No coalition can lower its cost of full
protection by leaving the pool.

In Section~\ref{sec-distortion} we specialize $\rho$ to a spectral
risk measure with continuous concave distortion $g$, so that
$\rho(1_A)=g(\mathsf P(A))$ for every event $A$. When the cap merges
distinct loss amounts, the linear rule satisfies the coalition
inequality for every measurable share if and only if $g$ is linear on
$[0,\mathsf P(X\ge a)]$. We express the difference in premiums in
PIR's layer notation. Section~\ref{sec-participation} applies the
characterization to participation in surplus. The appendix gives a proof
of the product theorem used in the equilibrium argument.

\section{The fuzzy core}\label{sec-core}

\subsection{Valuation and equal
priority}\label{valuation-and-equal-priority}

Let $(\Omega,\mathcal F,\mathsf P)$ be a probability space. We write
$\mathsf PX$ for the expectation of $X$ and $\mathsf P(A)$ for the
probability of $A$, with the same convention for other measures. All
losses are bounded and nonnegative. Equalities and inequalities between
random variables hold almost surely, and increasing means
non-decreasing.

Assume that $\rho:L^\infty\to\mathbb R$ is monotone, convex, cash
additive, comonotonically additive, and continuous from above and below.
In loss notation $\rho(W+c)=\rho(W)+c$ for constants $c$. Comonotone
additivity implies normalization and positive homogeneity, initially for
rational multipliers and then for real multipliers by continuity.
Convexity now implies subadditivity. We use monotonicity explicitly, as
in the representation ACD (2.4).\footnote{The positivity condition in
  ACD, Definition 2.3(1) of version 1, is weaker. On two states
  $2\max W-\min W$ is positive on nonnegative losses and has the other
  properties, but prices $(0,1)$ at 2 and $(1,1)$ at 1.}

Put $w(A):=\rho(1_A)$ and let $\mathcal S$ consist of the
probabilities $\mathsf Q\ll\mathsf P$ with $\mathsf QW\le\rho(W)$
for every bounded $W$. The capacity $w$ is submodular, since
$1_A+1_B=1_{A\cup B}+1_{A\cap B}$ and the two terms on the right are
comonotone. The dual and Choquet representations give, for $W\ge0$,
$$
\rho(W)=\max_{\mathsf Q\in\mathcal S}\mathsf QW
       =\int_0^\infty w(W>t)\,dt,
\qquad
\nabla\rho(W):=\{\mathsf Q\in\mathcal S:\mathsf QW=\rho(W)\}.
\eqnumber{eq-contact}
$$ We identify the probabilities with their densities in
$L^1(\mathsf P)$. The set $\mathcal S$ is convex and weakly compact
by continuity from above. In particular, the contact sets are nonempty.
See ACD, Section 4.1.

A contact $\mathsf Q$ for $W\ge0$ satisfies
$\mathsf Q(W>t)=w(W>t)$ for every $t\ge0$. Indeed,
$w(W>t)-\mathsf Q(W>t)$ is nonnegative and has integral zero by
Equation~\ref{eq-contact}. Both functions are right continuous by
continuity from below. It follows also that all contacts agree on the
distribution of $W$, including any atoms. No assumption of law
invariance is needed.

Fix $X\in L^\infty_+$ and riskless assets $a>0$. At settlement the
insurer pays $Y=X\wedge a$ and the policyholders retain $D=(X-a)^+$.
Under \textbf{equal priority} a policy promising $\xi\in[0,X]$ has
share $\lambda=\xi/X$ and receives $\lambda Y$. We set ratios with
denominator $X$ to zero on $\{X=0\}$. The policyholder's uninsured
loss is $\lambda D$.

For a measurable share $0\le\lambda\le1$ the highest premium
consistent with the outside quote is
$$
\Gamma(\lambda):=\rho(\lambda X)-\rho(\lambda D).
\eqnumber{eq-game}
$$ A price of $\mu(\lambda)$ leaves a saving of
$\rho(\lambda X)-\mu(\lambda)$ on full cover. The requirement that the
saving pay for the shortfall is exactly
$\mu(\lambda)\le\Gamma(\lambda)$. For the whole book, $Y$ and $D$
are increasing functions of $X$, so $\rho(X)=\rho(Y)+\rho(D)$ and
$\Gamma(1)=\rho(Y)$. An \textbf{efficient} price collects that amount.
For a constant share $t\in[0,1]$, positive homogeneity gives
$\mu(t)=t\mu(1)=t\Gamma(1)=\Gamma(t)$.

The identity $\lambda X=\lambda Y+\lambda D$ holds state by state.
Multiplying $Y$ and $D$ by the same random share can, however,
destroy comonotonicity. Consider a policyholder owed the same amount in
two default states. In the state with the larger aggregate loss the
policyholder recovers less and retains more. By subadditivity, $$
\rho(\lambda Y)-\Gamma(\lambda)
=\rho(\lambda Y)+\rho(\lambda D)-\rho(\lambda X)\ge0.
$$ Charging $\rho(\lambda Y)$ satisfies no-undercut. When the
inequality is strict, the coalition needs a further premium reduction
equal to the amount on the left to insure its share of the shortfall.

We take $\mu$ initially to be a positive finitely additive measure
vanishing on $\mathsf P$-null sets, and write $\mu(f)=\int f\,d\mu$.
The fuzzy core of ACD, Section 5.1, is $$
\widetilde{\mathcal C}(\Gamma):=
\{\mu:\mu(1)=\rho(Y),\ \mu(\lambda)\le\Gamma(\lambda)
                      \text{ for all }0\le\lambda\le1\}.
$$ The tests force countable additivity, as shown below. They also make
the choice of shares on zero-cost events immaterial. In fact,
$\Gamma(1_A)=\rho(Y1_A)$ by comonotonicity, and $X\le(M/a)Y$ for
$M:=\max(a,\|X\|_\infty)$. Thus $\Gamma(1_A)=0$ implies
$\rho(X1_A)=0$.

\subsection{The bounds of Artzner, Coculescu, and
Delbaen}\label{the-bounds-of-artzner-coculescu-and-delbaen}

For a random variable $W\ge0$ and a probability $\mathsf Q$, write
$W\cdot\mathsf Q$ for the measure $A\mapsto\mathsf Q(W1_A)$. For a
set of probabilities $\mathcal T$, write
$W\cdot\mathcal T:=\{W\cdot\mathsf Q:\mathsf Q\in\mathcal T\}$. We
give a direct proof of the two inclusions in ACD (5.5), using their
product theorem for the first.

\begin{proposition}[ACD, Theorem
5.6]\protect\hypertarget{prp-bounds}{}\label{prp-bounds}

The fuzzy core satisfies
$$
Y\cdot\nabla\rho(X)\ \subseteq\ \widetilde{\mathcal C}(\Gamma)
                      \ \subseteq\ Y\cdot\nabla\rho(Y).
\eqnumber{eq-bounds}
$$

\end{proposition}

\begin{proof}
Take $\mathsf Q\in\nabla\rho(X)$. Since $\rho(X)=\rho(Y)+\rho(D)$
and $\mathsf Q$ is dominated by $\rho$, we have
$\mathsf QY=\rho(Y)$ and $\mathsf QD=\rho(D)$. In particular,
$\mathsf Q$ is a contact for $D/a$.

The shortfall and recovery of each coalition satisfy $$
\lambda D=(D/a)(\lambda Y).
$$ Indeed, $Y=a$ wherever $D>0$. The factors are bounded and
nonnegative. The product theorem (ACD, Theorem 4.12, proved in the
appendix) gives a contact $\mathsf R$ for $\lambda D$ with
$\mathsf R(\lambda Y)\ge\mathsf Q(\lambda Y)$. It follows that
$$
\rho(\lambda X)\ \ge\ \mathsf R(\lambda X)
=\rho(\lambda D)+\mathsf R(\lambda Y)
\ \ge\ \rho(\lambda D)+\mathsf Q(\lambda Y),
\eqnumber{eq-product}
$$ with equality throughout at $\lambda=1$. Hence
$Y\cdot\mathsf Q\in\widetilde{\mathcal C}(\Gamma)$. Taking
$\lambda Y$ as the second factor avoids pasting measures on the
default event.\footnote{In step (ii) of the proof of Theorem 5.6, ACD
  (version 1, pp.~20--21) invoke Lemma 4.9, which requires
  $\mathsf Q_\lambda(E)=\mathsf Q(E)=w(E)$ for $E=\{X>a\}$. With
  second factor $\lambda1_E$, Theorem 4.12 at threshold zero compares
  masses on $E\cap\{\lambda>0\}$. For example, in
  Table~\ref{tbl-losses} take $\lambda=1_{\{X=180\}}$. The weights
  $(0.85,0.05,0.10)$ meet the product theorem's requirements since
  they give state 2 its maximum mass, but give $E$ only $0.15$
  instead of $0.20$. For $\lambda\vee\varepsilon$ with
  $0<\varepsilon<1$ the comparison covers all of $E$ and domination
  forces equality. The premium inequality passes to the limit as
  $\varepsilon\downarrow0$ by uniform convergence.}

For the second inclusion take $\mu\in\widetilde{\mathcal C}(\Gamma)$.
We use only efficiency and the no-undercut bound
$\mu(\lambda)\le\rho(\lambda Y)$, which follows from
$\mu(\lambda)\le\Gamma(\lambda)$ by subadditivity. In particular, if
$A_n\downarrow\varnothing$, then
$0\le\mu(A_n)\le\rho(Y1_{A_n})\downarrow0$ by continuity from above.
Thus $\mu$ is countably additive and we identify it with its density
in $L^1(\mathsf P)$.

For $f\in L^\infty_+$ choose a constant $b>0$ with
$b\ge\|f\|_\infty$. Apply no-undercut to $\lambda=f/b$ and multiply
by $b$ to obtain $\mu(f)\le\rho(fY)$. For signed $f\in L^\infty$
put $c=\|f\|_\infty$ and apply this bound to $f+c$. Efficiency and
subadditivity give $$
\mu(f)+c\rho(Y)=\mu(f+c)
\le\rho(fY+cY)\le\rho(fY)+c\rho(Y).
$$ Cancel $c\rho(Y)$ and apply the dual representation in
Equation~\ref{eq-contact}, which extends to signed arguments by cash
additivity. This gives $$
\mu(f)\le\rho(fY)=\max_{\mathsf R\in\mathcal S}\mathsf R(fY)
\qquad(f\in L^\infty).
$$

The maximizing measure may depend on $f$. The set $Y\cdot\mathcal S$
is convex and weakly compact, since evaluating $Y\cdot\mathsf R$ at
$f$ amounts to evaluating $\mathsf R$ at $fY\in L^\infty$. If
$\mu$ lay outside this set, separation would give a bounded $f$ for
which $\mu(f)$ strictly exceeds the maximum above. Hence
$\mu=Y\cdot\mathsf R$ for some $\mathsf R\in\mathcal S$ that works
for every $f$. Efficiency gives $\mathsf RY=\mu(1)=\rho(Y)$, so
$\mathsf R\in\nabla\rho(Y)$.
\end{proof}

The first half of the proof gives ACD, Theorem 3.4, directly. For any
book $X=\sum_{i=1}^nX_i$, choose a contact
$\mathsf Q\in\nabla\rho(X)$ for the unlimited aggregate loss. Put
$Y_i=(X_i/X)Y$ and charge policyholder $i$ the premium
$\pi_i=\mathsf QY_i$. For a coalition $J$ take
$\lambda=\sum_{i\in J}X_i/X$ in Equation~\ref{eq-product}. All
coalition constraints hold and the total premium attains its upper bound
$\rho(Y)$.

The shareholder receives $(a-X)^+=a-Y$ at settlement. Using
$\mathsf QY=\rho(Y)$ and cash additivity, we can write the minimum
shareholder contribution as $$
a-\rho(Y)=\mathsf Q\bigl((a-X)^+\bigr)=-\rho\bigl(-(a-X)^+\bigr).
$$ Two different premium reductions arise in the calculation. A
coalition's share of the default-free pool premium falls by
$\mathsf Q(\lambda D)$ when cover becomes defaultable. Its saving
relative to its own outside quote satisfies $$
\mathsf Q(\lambda D)\le\rho(\lambda D)
\le\rho(\lambda X)-\mathsf Q(\lambda Y).
$$ A coalition may need part of its saving from diversification,
$\rho(\lambda X)-\mathsf Q(\lambda X)$, to pay for shortfall cover.
Both inequalities are equalities for the whole book.

\subsection{A first-layer test}\label{a-first-layer-test}

Take the insurer's actual aggregate payment, the first layer
$Y=X\wedge a$, and make it the promised loss of a hypothetical
policyholder. A second policyholder is owed the excess $D=(X-a)^+$.
Together they are owed $X$.

The first layer gives its holder no priority in default. The first
policyholder's share of the total claim, $\lambda_*:=Y/X$, is also the
fraction the insurer pays on each claim. The result is \emph{equal
priority squared}. The first policyholder recovers $$
\lambda_*Y=\frac{Y^2}{X}=\left(\frac{Y}{X}\right)^2X.
$$ The first policyholder's shortfall is exactly the second
policyholder's recovery,
$$
H:=Y-\frac{Y^2}{X}=\lambda_*D=\frac{D}{X}Y=\frac{aD}{a+D}.
\eqnumber{eq-shortfall}
$$ Once $X$ reaches $a$, the payment $Y$ stays at
$a$ while $H$ increases strictly with $X$. The shortfall thus
recovers the ordering of losses that the cap erased.

Fix $\mathsf R\in\nabla\rho(Y)$ and let $v:=D/X$ be the fraction
unpaid. For any promise $0\le\xi\le X$ define the excess cost of full
protection by $$
e(\xi):=\mathsf R((1-v)\xi)+\rho(v\xi)-\rho(\xi)
       =\mathsf R(\lambda Y)-\Gamma(\lambda),\qquad \lambda=\xi/X.
$$ A positive excess is an overcharge. For the first layer
$e(Y)=\mathsf R(\lambda_*Y)-\Gamma(\lambda_*)$.

\begin{theorem}[Fuzzy core and first-layer
test]\protect\hypertarget{thm-core}{}\label{thm-core}

Under equal priority, $$
\widetilde{\mathcal C}(\Gamma)=Y\cdot\nabla\rho(X).
$$ More precisely, for $\mathsf R\in\nabla\rho(Y)$ the following
conditions are equivalent.

\begin{enumerate}
\def\labelenumi{\arabic{enumi}.}
\tightlist
\item
  The first-layer premium satisfies
  $\mathsf R(\lambda_*Y)\le\Gamma(\lambda_*)$.
\item
  $\mathsf R\in\nabla\rho(X)$.
\item
  $Y\cdot\mathsf R\in\widetilde{\mathcal C}(\Gamma)$.
\end{enumerate}

Let $e_*:=e(Y)$ and $e_X:=\rho(X)-\mathsf RX$. Then $e_X\ge0$ by
domination, and $$
(a/M)^2e_X\ \le\ e_*=\rho(H)-\mathsf RH\ \le\ e_X.
\eqnumber{eq-gap}
$$

For every promise $0\le\xi\le X$ and every policy limit $0<c\le a$,
$$
e(\xi)\le\frac{\|\xi\|_\infty}{a}\,e_*,
\qquad
\max_{0\le\eta\le X\wedge c}e(\eta)=e(X\wedge c)=\frac{c}{a}\,e_*.
$$

\end{theorem}

\begin{proof}
Proposition~\ref{prp-bounds} gives $2\Rightarrow3$, and
$3\Rightarrow1$ follows by taking the specified share. To prove
$1\Rightarrow2$, we establish Equation~\ref{eq-gap} for any
$\mathsf R\in\nabla\rho(Y)$.

The test coalition can obtain full cover for $\rho(Y)$ and cover its
shortfall for $\rho(H)$. As $\mathsf RY=\rho(Y)$, its excess cost in
the pool is $$
e_*=\mathsf R(Y-H)+\rho(H)-\rho(Y)=\rho(H)-\mathsf RH\ge0.
$$ Condition 1 says that $e_*\le0$ and therefore forces $e_*=0$.

For $t\ge a$ write $d(t):=w(X>t)-\mathsf R(X>t)\ge0$. Comonotonicity
gives $e_X=\rho(D)-\mathsf RD$. For $t>a$ the events
$\{H>a-a^2/t\}$ and $\{X>t\}$ coincide. Changing variables in the
two tail integrals for $H$ gives $$
e_*=\int_a^M\frac{a^2}{t^2}\,d(t)\,dt,
\qquad
e_X=\int_a^M d(t)\,dt.
$$ Since $(a/M)^2\le a^2/t^2\le1$ on $[a,M]$, the bounds in
Equation~\ref{eq-gap} follow. Under condition 1 we have $e_*=0$, so
the lower bound forces $e_X=0$. Thus $\mathsf RX=\rho(X)$, proving
$1\Rightarrow2$. The upper inclusion in Proposition~\ref{prp-bounds}
now puts every fuzzy-core price in $Y\cdot\nabla\rho(X)$.

\emph{Maximum overcharge.} Put $F(W):=\rho(W)-\mathsf RW$. The
functional $F$ is nonnegative, sublinear, and comonotonically
additive. Since $F(Y)=0$ and $vY=av=H$, $$
e(\xi)=F(v\xi)-F(\xi),\qquad e_*=aF(v).
$$ Write $b=\|\xi\|_\infty$. For any event $A$,
$\xi1_A=\xi\wedge b1_A$. By submodularity of $w$ integrated over
upper level sets, $\rho$ satisfies the lattice inequality. Subtracting
the linear functional $\mathsf R$ preserves that inequality, so $$
F(\xi1_A)+F(\xi\vee b1_A)\le F(\xi)+bF(1_A).
$$ Drop the nonnegative second term. For $A_j=\{v\ge j/n\}$,
$1\le j\le n$, put $v_n=n^{-1}\sum_j1_{A_j}$. Subadditivity on the
left and nesting of the $A_j$ on the right give $$
F(v_n\xi)\le\frac1n\sum_{j=1}^n F(\xi1_{A_j})
\le F(\xi)+\frac{b}{n}\sum_{j=1}^n F(1_{A_j})
=F(\xi)+bF(v_n).
$$ Since $v_n\to v$ uniformly and $F$ is continuous in the uniform
norm, $e(\xi)\le bF(v)=(b/a)e_*$.

For $0<c\le a$, decompose $Y$ into the comonotone layers
$X\wedge c$ and $(Y-c)^+$. As $F(Y)=0$, we have
$F(X\wedge c)=0$. Also $v(X\wedge c)=cv$, since $v>0$ only when
$X>a$. Thus $e(X\wedge c)=cF(v)$. Every competing promise has
$b\le c$, so the first layer attains the maximum.
\end{proof}

When default is possible, $\|X\wedge c\|_\infty=c$ for each
$0<c\le a$. All these layers attain the maximum of
$e(\xi)/\|\xi\|_\infty$ over all nonzero promises, including promises
larger than $a$. If $\mathsf RX<\rho(X)$, every such layer is
overpriced.

The overcharge bound also gives a proof of ACD, Theorem 3.4, independent
of the product theorem. The three terms in $X=Y+av+D^2/(a+D)$ are
increasing functions of $X$. A contact for $X$ therefore supports
both $Y$ and $v$. Hence $e_*=0$ and $e(\xi)\le0$ for every
promise. Pricing the original recoveries under that contact collects
$\rho(Y)$ and satisfies every coalition constraint.

\textbf{Universal lifting.} The cap preserves the ordering of losses
below $a$ and ties all losses at or above $a$. Within that tie the
shortfall $H$ of the first layer increases strictly with $X$. By
Equation~\ref{eq-gap}, a contact for $Y$ passes the first-layer test
if and only if it is also a contact for $H$. Thus $$
\nabla\rho(X)=\nabla\rho(Y)\cap\nabla\rho(H).
$$

Fix $X$ and $\rho$. Write $Y_a=X\wedge a$ and let $\Gamma_a$
denote the game with assets $a>0$. Each $\mathsf Q\in\nabla\rho(X)$
prices recoveries at every asset level. Conversely, given any
$\mu_a\in\widetilde{\mathcal C}(\Gamma_a)$, Theorem~\ref{thm-core}
gives a $\mathsf Q\in\nabla\rho(X)$ with $\mu_a=Y_a\cdot\mathsf Q$.
At any other asset level $b>0$ the same contact gives $$
\mu_b=Y_b\cdot\mathsf Q
     =\frac{X\wedge b}{X\wedge a}\cdot\mu_a
     \in\widetilde{\mathcal C}(\Gamma_b).
$$ The ratio is the density of $\mu_b$ relative to $\mu_a$, set to
zero on $\{X=0\}$. Interchanging $a$ and $b$ gives the inverse, so
the two fuzzy cores are in one-to-one correspondence. In particular,
taking $b\ge\|X\|_\infty$ gives the unique lift of $\mu_a$ to full
cover, $X\cdot\mathsf Q=(X/Y_a)\cdot\mu_a$. Any two contacts
representing $\mu_a$ agree on $\{X>0\}$, where division by $Y_a$
recovers $\mathsf Q$.

Both constants in Equation~\ref{eq-gap} are sharp over the class of
losses bounded by a common $M>a$. On two equiprobable states take
losses $a\le x<z\le M$, $w(A)=\sqrt{\mathsf P(A)}$, and
$\mathsf R=\mathsf P$. The recovery is constant, and $e_X>0$. The
function $d$ is constant and positive on $[x,z)$ and zero elsewhere,
giving $e_*/e_X=a^2/(xz)$. Letting $x$ and $z$ approach $M$
gives the lower bound. Letting them approach $a$ gives the upper
bound.

\section{Fractional participation and
subdivision}\label{sec-subdivision}

\subsection{Premium vectors on a fixed
book}\label{premium-vectors-on-a-fixed-book}

A coalition of policyholders in a given portfolio can form only sums of
its constituent claims. The fuzzy game of Aubin
(\citeproc{ref-Aubin1981}{1981}) allows each unit to participate at a
constant rate between zero and one. Denault
(\citeproc{ref-Denault2001}{2001}) and Delbaen
(\citeproc{ref-Delbaen2000}{2000, sec. 8.2}) apply fractional
participation to the cost of a portfolio valued by a single coherent
risk measure. In the insurance game the maximum premium is a difference
of two such values. The difference need not be convex.

Keep $X=\sum_i X_i$, the assets $a$, and the original recoveries
$Y_i=(X_i/X)Y$ fixed. Set $D_i=X_i-Y_i$ and $W_t=\sum_i t_iW_i$
for $W=X,Y,D$ and $t\in\mathbb R^n$. The fractional participation
test for a vector $\pi$ is
$$
t\cdot\pi\le\rho(X_t)-\rho(D_t),\qquad t\in[0,1]^n.
\eqnumber{eq-fractions}
$$ The part of each policy outside the coalition remains
insured. In particular, $Y_t$ is the coalition's recovery in the
original book. Recalculating the recovery as $X_t\wedge a$ would give
the coalition first priority over the remaining business.

An \textbf{equilibrium} for the fixed book is a nonnegative premium
vector with $\sum_i\pi_i=\rho(Y)$ satisfying
Equation~\ref{eq-fractions} for all $t\in\{0,1\}^n$. A
\textbf{subdivision} replaces each $X_i$ by finitely many nonnegative
promises $X_{ij}$ with $\sum_jX_{ij}=X_i$. An equilibrium on the
subdivision preserves the original premiums if $\sum_j\pi_{ij}=\pi_i$
for each $i$.

\begin{theorem}[Subdivision of a fixed
book]\protect\hypertarget{thm-book}{}\label{thm-book}

For an efficient premium vector $\pi$ the following conditions are
equivalent.

\begin{enumerate}
\def\labelenumi{\arabic{enumi}.}
\tightlist
\item
  The fractional participation test holds for every $t\in[0,1]^n$.
\item
  For some $0<\eta<1$ it holds for every $t\in[1-\eta,1]^n$.
\item
  There exists a single $\mathsf Q\in\nabla\rho(X)$ with
  $\pi_i=\mathsf QY_i$ for all $i$.
\item
  Every finite subdivision admits an equilibrium preserving the original
  premiums.
\item
  For every integer $m\ge1$, there is an equilibrium preserving the
  original premiums when each $X_i$ is split into $m$ equal parts
  $X_i/m$.
\end{enumerate}

\end{theorem}

\begin{proof}
Condition 3 implies 1 by Equation~\ref{eq-product} with
$\lambda=X_t/X$, and 1 implies 2.

For $2\Rightarrow3$ we adapt the perturbation argument in Delbaen's
differentiation theorem to allow multiple contacts for $X$. See
Delbaen (\citeproc{ref-Delbaen2000}{2000}, Proposition 5, pp.~32--33).

Assume 2 and take any signed direction $h\in\mathbb R^n$. For all
sufficiently small $\varepsilon>0$, $$
t=\frac{\mathbf 1+\varepsilon h}{1+\varepsilon\|h\|_\infty}
\in[1-\eta,1]^n.
$$ Apply Equation~\ref{eq-fractions} and multiply by the denominator.
Choose $\mathsf Q_\varepsilon\in\nabla\rho(X+\varepsilon X_h)$.
Efficiency, homogeneity, and domination give $$
\begin{aligned}
\rho(Y)+\varepsilon h\cdot\pi
&\le\rho(X+\varepsilon X_h)-\rho(D+\varepsilon D_h)\\
&\le\mathsf Q_\varepsilon(Y+\varepsilon Y_h)\\
&\le\rho(Y)+\varepsilon\mathsf Q_\varepsilon Y_h.
\end{aligned}
$$ Cancel $\rho(Y)$ and divide by $\varepsilon$. A weak cluster
point of the $\mathsf Q_\varepsilon$ as $\varepsilon\downarrow0$
belongs to $\nabla\rho(X)$, since $X+\varepsilon X_h$ converges
uniformly to $X$ and $\rho$ is Lipschitz in the uniform norm. It
follows that $$
h\cdot\pi\le\max_{\mathsf Q\in\nabla\rho(X)}\mathsf QY_h
\qquad(h\in\mathbb R^n).
$$ The right side is the support function of the compact convex set of
premium vectors in condition 3. Separation places $\pi$ in that set.
Thus a single contact works for every unit even though the limiting
contact can depend on $h$.

Condition 3 implies 4 by using the same $\mathsf Q$ to price the
recoveries of all pieces. Taking equal subdivisions gives
$4\Rightarrow5$.

Assume 5 and fix $m$. Permuting the premiums among the $m$ copies of
each policy merely permutes the coalition constraints. Averaging over
these permutations preserves each original premium and gives another
equilibrium, since the constraints are linear in the premiums. Each copy
of $X_i/m$ now costs $\pi_i/m$. A coalition taking $k_i$ copies of
each policy $i$ gives Equation~\ref{eq-fractions} for $t_i=k_i/m$.
It suffices to take $m=2^r$ for $r=1,2,\ldots$. These vectors are
dense in $[0,1]^n$, so continuity gives~1.
\end{proof}

The extension in condition 4 allows different prices for the pieces
under different subdivisions. The theorem implies that a single measure
can price all the pieces of all subdivisions consistently. Without the
requirement to preserve the original premiums, existence on each
subdivision follows immediately from Proposition~\ref{prp-bounds}.

\textbf{Necessity for general recoveries.} Let $\rho$ be any coherent
price on $L^\infty$ continuous from above and below. Allow any
recovery $0\le Y\le X$ shared proportionally, put $D=X-Y$, and
retain Equation~\ref{eq-game} and the efficiency requirement
$\mu(1)=\rho(Y)$. The whole-book test and subadditivity force $$
\rho(Y)=\mu(1)\le\rho(X)-\rho(D)\le\rho(Y).
$$ Thus price additivity is necessary for a nonempty core. Moreover, $$
\widetilde{\mathcal C}(\Gamma)\subseteq Y\cdot\nabla\rho(X).
$$

Indeed, the dual maximum in Equation~\ref{eq-contact} still holds. By
Hahn--Banach, $\rho$ is the support function of the weak-star compact
set of dominated linear functionals. Monotonicity and cash additivity
make them finitely additive probabilities, and continuity from above
makes them countably additive. For $h\in L^\infty$ replace
$h\cdot\pi$, $X_h$, $Y_h$, and $D_h$ in the directional argument
by $\mu(h)$, $hX$, $hY$, and $hD$. Testing only shares uniformly
close to one gives $$
\mu(h)\le\max_{\mathsf Q\in\nabla\rho(X)}\mathsf Q(hY).
$$ Separation gives the inclusion.

Price additivity alone does not suffice for the reverse inclusion. On
two states let $\rho(W)=(1-k)\min W+k\max W$ with $1/2<k<1$. Take
$X=(2,3)$ and $Y=(1,2)$. The shortfall is constant at 1, so prices
add. The only contact for $X$ is $\mathsf Q=(1-k,k)$. The share
$\lambda=(1,2/3)$ has a constant claim of 2, yet $$
\mathsf Q(\lambda Y)=1+k/3>(4-k)/3=\Gamma(\lambda).
$$ The fuzzy core is empty.

For the capped recovery under the assumptions of Theorem~\ref{thm-core},
Proposition~\ref{prp-bounds} supplies the reverse inclusion. This gives
a second proof of Equation~\ref{eq-core}. When a contact for $Y$ fails
to support $X$, the first-layer proof also identifies an overpriced
policy and bounds the excess.

\subsection{Rules for all insurable
promises}\label{rules-for-all-insurable-promises}

ACD, Definition 5.1, consider an affine premium rule $\phi$ on the
order interval $[0,X]$. For such a rule testing the two policies
$\xi$ and $X-\xi$ for each $0\le\xi\le X$ tests every share. The
following consequence of Theorem~\ref{thm-core} gives the converse to
ACD, Theorem 5.7, under efficiency.

\begin{corollary}[Efficient premium
rules]\protect\hypertarget{cor-rules}{}\label{cor-rules}

An affine map $\phi:[0,X]\to\mathbb R_+$ satisfies $\phi(X)=\rho(Y)$
and $$
\phi(\xi)+\rho\bigl((\xi/X)D\bigr)\le\rho(\xi)
\qquad(0\le\xi\le X)
$$ if and only if there is a $\mathsf Q\in\nabla\rho(X)$ such that
$$
\phi(\xi)=\mathsf Q\bigl((\xi/X)Y\bigr)
\qquad(0\le\xi\le X).
\eqnumber{eq-rule}
$$

\end{corollary}

\begin{proof}
The inequality at zero forces $\phi(0)=0$. The function
$F(\lambda):=\phi(\lambda X)$ is therefore homogeneous for multipliers
in $[0,1]$. Applying affinity at the midpoint of two shares gives
additivity when their sum is at most one. Positivity then gives
monotonicity. Put $\mu(A)=F(1_A)$. Additivity gives
$F(\lambda)=\mu(\lambda)$ for simple shares, and bracketing by simple
shares differing by at most $1/m$ gives the identity for all shares.
Apply Theorem~\ref{thm-core} with $\lambda=\xi/X$.
Proposition~\ref{prp-bounds} gives the converse.
\end{proof}

Efficiency cannot be omitted from Corollary~\ref{cor-rules}. The zero
rule satisfies the coalition inequalities and misses the total premium
whenever $\rho(Y)>0$. At $a=0$ the tests require every nonnegative
premium to vanish, and the first-layer test loses its ability to
identify a contact.

\section{Linear and lifted prices}\label{sec-distortion}

\subsection{The tie at the asset
level}\label{the-tie-at-the-asset-level}

Assume now that $w(A)=g(\mathsf P(A))$, where $g$ is continuous,
increasing, and concave, with $g(0)=0$ and $g(1)=1$. For a loss
$W$ define the \textbf{canonical contact} $\mathsf Q_W$ by averaging
the density of any contact $\mathsf Q$ for $W$ conditionally on
$W$. All contacts agree on the distribution of $W$, so the average
is independent of the choice of $\mathsf Q$ and still prices $W$
fully.

To verify domination, fix an event $A$ and put
$f=\mathsf P(A\mid W)$. By the definition of conditional expectation
and Jensen's inequality, $$
\mathsf Q_W(A)=\mathsf Qf\le\rho(f)
=\int_0^1g\bigl(\mathsf P(f>t)\bigr)\,dt
\le g(\mathsf Pf)=g(\mathsf P(A)).
$$ Integration of the event inequalities and cash additivity give
domination on $L^\infty$. On a tie $W=z$ of positive probability the
canonical density is constant and equals $$
\frac{g(\mathsf P(W\ge z))-g(\mathsf P(W>z))}{\mathsf P(W=z)}.
$$ Thus the conditional probabilities within a tie are the physical
probabilities whenever the tie has positive price. The convention agrees
with Cherny and Orlov (\citeproc{ref-Cherny2011}{2011}, Theorem 2.3) in
loss notation. Their uniqueness theorem for weighted value at risk uses
an atomless space and additional axioms.

The \textbf{linear} rule uses $\mathsf Q_Y$ and the \textbf{lifted}
rule uses $\mathsf Q_X$ to price the same payments, following PIR,
Chapter 14, Definitions 11 and 12. Both rules are linear in the payment.
A lift in PIR is one-to-one. When distinct states have the same
unlimited loss we use the quasi-lifted convention of PIR, Remark 248,
which divides the weight of the remaining tie in proportion to physical
probability. Theorem~\ref{thm-core} allows all contacts for $X$ and
does not impose that convention.

\begin{corollary}[Linear
pricing]\protect\hypertarget{cor-linear}{}\label{cor-linear}

Put $T=\{X\ge a\}$ and $p=\mathsf P(T)$. Suppose $p>0$ and $X$
is nonconstant conditionally on $T$. The linear rule belongs to the
fuzzy core if and only if it agrees with the lifted rule on every
measurable share. Both conditions are equivalent to linearity of $g$
on $[0,p]$. The two rules also agree if $p=0$ or $X$ is constant
on $T$.

\end{corollary}

\begin{proof}
Put $S(t)=\mathsf P(X>t)$. For $t\ge a$ the discrepancy in the proof
of Theorem~\ref{thm-core} for $\mathsf R=\mathsf Q_Y$ is $$
d(t)=g(S(t))-\frac{S(t)}p g(p),
$$ since $\mathsf Q_Y$ has density $g(p)/p$ on $T$. Conditional
variation gives an interval of positive length on which $0<S(t)<p$. If
the linear rule is in the fuzzy core, the integral of $d$ vanishes.
Concavity then gives equality with the chord from 0 to $p$ at an
interior point, which forces linearity on the entire interval.

Conversely, linearity gives $d(t)=0$ for all $t\ge a$. By
Theorem~\ref{thm-core}, $\mathsf Q_Y$ is a contact for $X$. Its
density is measurable with respect to $X$, so
$\mathsf Q_Y=\mathsf Q_X$. Agreement implies membership in the fuzzy
core by Proposition~\ref{prp-bounds}. If the cap merges no distinct
values, $X$ is an increasing function of $Y$ and the same conclusion
follows from the tail identities.
\end{proof}

\textbf{Risk neutrality in the tail.} Jouini et al.
(\citeproc{ref-Jouini2008}{2008}, Definition 3.3 and Lemma 3.1(i),
pp.~279--280) test risk aversion by replacing an endowment on a lower
tail event by its conditional mean. For the endowment $-X$ the lower
tail corresponds to the largest losses. In their atomless setting a
comonotone law-invariant utility exhibits strict risk aversion on all
lower tail events if and only if $g$ has no linear segment starting at
zero. Corollary~\ref{cor-linear} specifies how far such a segment must
extend for indifference on $T$.

Put $\bar X=X1_{T^c}+\mathsf P(X\mid T)1_T$. Since
$\bar X=Y+\mathsf P(D\mid T)1_T$ is a sum of comonotone losses, $$
\rho(\bar X)=\rho(Y)+g(p)\mathsf P(D\mid T)=\mathsf Q_YX.
$$ For $\mathsf R=\mathsf Q_Y$, the gap $e_X$ in
Theorem~\ref{thm-core} is exactly the reduction in price from averaging
the losses on $T$. Under the hypotheses of Corollary~\ref{cor-linear}
it vanishes if and only if $g(s)=ks$ throughout $[0,p]$, where
$k=g(p)/p$. In that case every contact $\mathsf Q$ for $X$
satisfies $\mathsf Q(A)\le k\mathsf P(A)$ for $A\subseteq T$.
Applying the same bound to $T\setminus A$ forces equality since
$\mathsf Q(T)=kp$. The tail as a whole can receive weight $g(p)>p$.
Within the tail, $\mathsf Q(\cdot\mid T)=\mathsf P(\cdot\mid T)$, so
the tail contributes $g(p)\mathsf P(\lambda Y\mid T)$ to the premium
under both rules.

\subsection{Layer shares}\label{layer-shares}

For a promise $\xi$ let $r=\xi/X$. Keep $\mathsf Q_X$ fixed as the
asset level varies. Following PIR (14.20) and (14.23), define the layer
shares $$
\alpha_\xi(t):=\mathsf P(r\mid X>t),\qquad
\beta_\xi(t):=\mathsf Q_X(r\mid X>t).
$$ Use zero when the conditioning event is null under the corresponding
probability. Integrating $rY=\int_0^a r1_{\{X>t\}}\,dt$ gives the
expected payment and the lifted premium, $$
\mathsf P(rY)=\int_0^a\alpha_\xi(t)S(t)\,dt,\qquad
\mathsf Q_X(rY)=\int_0^a\beta_\xi(t)g(S(t))\,dt.
$$ The second identity is ACD (5.6) for the canonical contact, expressed
in the layer notation of PIR (14.25). The first is PIR (14.21).

The two canonical contacts coincide below $a$ and give $T$ the same
mass $g(p)$. Indeed, $\mathsf Q_Y$ is obtained by averaging the
density of $\mathsf Q_X$ given $Y$, since $\mathsf Q_X$ is a
contact for $Y$. The averaging changes the density only on $T$. For
$p>0$ it follows that
$$
\pi_\xi^{\mathrm{lin}}-\pi_\xi^{\mathrm{lift}}
=a\,g(p)\bigl(\alpha_\xi(a-)-\beta_\xi(a-)\bigr).
\eqnumber{eq-difference}
$$ The left limits include losses exactly equal to the
assets. In particular, the group of states involved in the comparison
can be larger than the default event $\{X>a\}$.

On a fixed book take $\xi=\sum_{i\in J}X_i$ for each coalition $J$.
The linear vector is an equilibrium if and only if the difference in
Equation~\ref{eq-difference} is at most
$\Gamma(\xi/X)-\pi_\xi^{\mathrm{lift}}$ for each of these promises.
The latter amount is the part of the coalition's premium saving left
after buying shortfall cover.

\subsection{A three-state example}\label{sec-example}

Two policyholders, $A$ and $B$, each insure their entire loss with
the same insurer. Take $a=60$ and $g(s)=\sqrt{s}$.
Table~\ref{tbl-losses} gives the individual losses, recoveries and state
probabilities. The insurer pays 60 with probability $0.04$, so both
rules collect $60g(0.04)=12$.

\begin{longtable}[]{@{}
  >{\raggedleft\arraybackslash}p{(\linewidth - 16\tabcolsep) * \real{0.0843}}
  >{\raggedleft\arraybackslash}p{(\linewidth - 16\tabcolsep) * \real{0.0843}}
  >{\raggedleft\arraybackslash}p{(\linewidth - 16\tabcolsep) * \real{0.0843}}
  >{\raggedleft\arraybackslash}p{(\linewidth - 16\tabcolsep) * \real{0.0602}}
  >{\raggedleft\arraybackslash}p{(\linewidth - 16\tabcolsep) * \real{0.0843}}
  >{\raggedleft\arraybackslash}p{(\linewidth - 16\tabcolsep) * \real{0.0843}}
  >{\raggedleft\arraybackslash}p{(\linewidth - 16\tabcolsep) * \real{0.1566}}
  >{\raggedleft\arraybackslash}p{(\linewidth - 16\tabcolsep) * \real{0.1807}}
  >{\raggedleft\arraybackslash}p{(\linewidth - 16\tabcolsep) * \real{0.1807}}@{}}
\caption{Losses and recoveries for $A$ and $B$ under equal priority
with assets of 60.}\label{tbl-losses}\tabularnewline
\toprule\noalign{}
\begin{minipage}[b]{\linewidth}\raggedleft
State
\end{minipage} & \begin{minipage}[b]{\linewidth}\raggedleft
$X_A$
\end{minipage} & \begin{minipage}[b]{\linewidth}\raggedleft
$X_B$
\end{minipage} & \begin{minipage}[b]{\linewidth}\raggedleft
$X$
\end{minipage} & \begin{minipage}[b]{\linewidth}\raggedleft
$Y_A$
\end{minipage} & \begin{minipage}[b]{\linewidth}\raggedleft
$Y_B$
\end{minipage} & \begin{minipage}[b]{\linewidth}\raggedleft
$\mathsf P$
\end{minipage} & \begin{minipage}[b]{\linewidth}\raggedleft
$\mathsf Q_Y$
\end{minipage} & \begin{minipage}[b]{\linewidth}\raggedleft
$\mathsf Q_X$
\end{minipage} \\
\midrule\noalign{}
\endfirsthead
\toprule\noalign{}
\begin{minipage}[b]{\linewidth}\raggedleft
State
\end{minipage} & \begin{minipage}[b]{\linewidth}\raggedleft
$X_A$
\end{minipage} & \begin{minipage}[b]{\linewidth}\raggedleft
$X_B$
\end{minipage} & \begin{minipage}[b]{\linewidth}\raggedleft
$X$
\end{minipage} & \begin{minipage}[b]{\linewidth}\raggedleft
$Y_A$
\end{minipage} & \begin{minipage}[b]{\linewidth}\raggedleft
$Y_B$
\end{minipage} & \begin{minipage}[b]{\linewidth}\raggedleft
$\mathsf P$
\end{minipage} & \begin{minipage}[b]{\linewidth}\raggedleft
$\mathsf Q_Y$
\end{minipage} & \begin{minipage}[b]{\linewidth}\raggedleft
$\mathsf Q_X$
\end{minipage} \\
\midrule\noalign{}
\endhead
\bottomrule\noalign{}
\endlastfoot
0 & 0 & 0 & 0 & 0 & 0 & 0.96 & 0.80 & 0.80 \\
1 & 60 & 30 & 90 & 40 & 20 & 0.03 & 0.15 & 0.10 \\
2 & 60 & 120 & 180 & 20 & 40 & 0.01 & 0.05 & 0.10 \\
\end{longtable}

Although $A$ is owed 60 in both loss states, its recovery falls from
40 to 20 as its shortfall rises from 20 to 40. $A$ alone supplies the
first-layer test of Theorem~\ref{thm-core}. The loss pairs imply
$X_A=X\wedge60$ and $X_B=(X-60)^+$ for $X=X_A+X_B$, even though
both policies cover losses from the first dollar. Thus $B$ recovers
$(D/X)Y=H$, exactly $A$'s shortfall.

\begin{samepage}

\textbf{Premiums for $A$ and $B$.} $A$'s share of total claims is
$2/3$ in state 1 and $1/3$ in state 2. Thus
$\alpha_{X_A}(60-)=7/12$ and $\beta_{X_A}(60-)=1/2$. By
Equation~\ref{eq-difference} the linear premium for $A$ exceeds the
lifted premium by $60(0.2)(7/12-1/2)=1$. The linear and lifted premium
vectors are $(7,5)$ and $(6,6)$, respectively.

$A$ can buy full cover for 12 and shortfall cover for
$20(0.2)+20(0.1)=6$. The corresponding prices for $B$ are 15 and 9.
The linear premiums save 5 and 10, respectively. Thus $A$ is short by
1 and $B$ has 1 to spare. Lifted pricing saves each exactly the cost
of shortfall cover. On the default tie, $A$'s share is countermonotone
with $X$, so when the lift moves weight from state 1 to state 2, $A$
pays less and $B$ pays more.

\end{samepage}

\textbf{Why Theorem~\ref{thm-core} requires a contact for $Y$.} The
weights $\mathsf R=(0.80,0,0.20)$ give premiums $(4,8)$ and collect
$\mathsf RY=\rho(Y)=12$. They pass the first-layer test since $A$
pays $4\le12-6=6$. Yet $B$ pays $8>15-9=6$, so the price lies
outside the fuzzy core. Domination fails on state 2, where
$\mathsf R(\{2\})=0.20>g(0.01)=0.10$.

\textbf{A different book.} Keep the same aggregate loss $X$ and
consider two new policyholders, $U$ and $V$, with loss pairs
$(0,0)$, $(90,0)$ and $(0,180)$ in states 0, 1 and 2. Write
$c(J)=\Gamma(X_J/X)$ for a coalition with total claim $X_J$. The
individual limits are $c(U)=6\sqrt3$ and $c(V)=6$. The linear vector
$(9,3)$ and the lifted vector $(6,6)$ both satisfy the two limits
and collect 12. Every contact for $X$ has the masses in the
$\mathsf Q_X$ column of Table~\ref{tbl-losses}, so the linear vector
has no representation as in Theorem~\ref{thm-book}.

Consider the coalition taking all of $U$ and a fraction
$1-\varepsilon$ of $V$, where $0<\varepsilon<1/2$. Both the
promise and the shortfall are largest in state 2. Their prices are
$27-18\varepsilon$ and $15-12\varepsilon$, respectively. The
coalition's limit is $12-6\varepsilon$, whereas the linear charge is
$12-3\varepsilon$. The overcharge is $3\varepsilon$.

\textbf{Subdivision.} Split $V$ equally into $V_1$ and $V_2$. Each
pair $J_i=\{U,V_i\}$ is owed 90 in either loss state and has
shortfalls of 30 and 60. Thus $c(J_i)=18-9=9$. Keeping the premium of
$U$ at 9 leaves nothing for either piece of $V$. No division of the
original 3 can work. The lifted premiums $(6,3,3)$ attain both
pairwise limits and satisfy every coalition by
Proposition~\ref{prp-bounds}.

The two books illustrate the normalization in Theorem~\ref{thm-core}.
Each pair $J_i$ is owed $1.5Y$. Linear pricing charges
$9+1.50=10.50$ against a limit of 9. The pair is overcharged by 1.50
and $A$ by 1. Dividing by their respective maximum claims gives the
same rate, $1.50/90=1/60$.

\textbf{Nonconvexity.} The three-policy cost game fails submodularity.
For the two pairs, $$
c(J_1)+c(J_2)=18
<12+6\sqrt3=c(J_1\cup J_2)+c(J_1\cap J_2).
$$ The fractional cost fails convexity as well. For
$f(s):=\Gamma((X_U+sX_V)/X)$, $$
f(1/4)=3+\tfrac92\sqrt3
>\tfrac12\bigl(f(0)+f(1/2)\bigr)=\tfrac12(6\sqrt3+9).
$$ At $s=1/4$ the two positive shortfalls are both 30, while the
promises are 90 and 45. The change in the ordering of the shortfalls
occurs before the change in the ordering of the promises.

\section{Participation in surplus}\label{sec-participation}

A related distinction between the two contact sets arises in the model
of Coculescu and Delbaen (\citeproc{ref-Coculescu2022a}{2022, sec.
5.1}). They set total assets equal to the price of the total promise,
including the initial equity, and distribute any surplus to the
participants. Their Proposition 5.4 concerns the single valuation
$\lambda\mapsto\rho(\lambda X)$. Once the payoffs are specified, their
condition (103) involves the cost of the residual risk as well. We
consider their payoffs (68) with deterministic shares of surplus.

Use $X$ for their $Z$, put $a=\rho(X)>0$, and write
$S_0=(a-X)^+$. Fix $\mathsf Q^*\in\nabla\rho(X)$ and charge
$\pi^*=X\cdot\mathsf Q^*$. Let $\theta$ be a probability measure
absolutely continuous with respect to $\mathsf P$. A coalition with
share $\lambda$ receives $$
W(\lambda)=\lambda Y+\theta(\lambda)S_0,
\qquad \theta(\lambda)=\int\lambda\,d\theta.
$$ The value of the surplus is
$b:=\mathsf Q^*S_0=a-\rho(Y)=\rho(D)=-\rho(-S_0)$. Define the premium
net of participation by $\delta:=\pi^*-b\theta$.

\begin{samepage}

\begin{corollary}[Deterministic shares of
surplus]\protect\hypertarget{cor-surplus}{}\label{cor-surplus}

The coalition inequalities
$$
\pi^*(\lambda)+\rho\bigl(\lambda X-W(\lambda)\bigr)\le\rho(\lambda X)
\qquad(0\le\lambda\le1)
\eqnumber{eq-surplus}
$$ hold if and only if $\delta=Y\cdot\mathsf Q$ for some
$\mathsf Q\in\nabla\rho(X)$. For $b>0$ the admissible sharing
measures are precisely $$
\theta=\frac{X\cdot\mathsf Q^*-Y\cdot\mathsf Q}{b},
\qquad
\mathsf Q\in\nabla\rho(X),\quad Y\cdot\mathsf Q\le X\cdot\mathsf Q^*.
$$

\end{corollary}

\end{samepage}

\begin{proof}
The variables $\lambda D$ and $-\theta(\lambda)S_0$ are comonotone
because they have opposite signs and disjoint supports. Consequently $$
\rho\bigl(\lambda X-W(\lambda)\bigr)
=\rho(\lambda D)-b\theta(\lambda).
$$ Thus Equation~\ref{eq-surplus} is equivalent to
$\delta(\lambda)\le\Gamma(\lambda)$. We have
$\delta(1)=a-b=\rho(Y)$. The tests imply positivity since
$\delta(1_{A^c})\le\rho(Y1_{A^c})\le\rho(Y)$ for every $A$.
Theorem~\ref{thm-core} proves the equivalence. For $b>0$ the numerator
in the formula for $\theta$ has mass $b$ and the measure inequality
ensures positivity.
\end{proof}

For $b>0$, taking $\mathsf Q=\mathsf Q^*$ gives the sharing measure
$D\cdot\mathsf Q^*/b$ in Coculescu and Delbaen, Theorem 5.13(a). Their
equation (104) requires only $\delta(\lambda)\le\rho(\lambda Y)$. That
inequality follows from their (103), reproduced in
Equation~\ref{eq-surplus}. The reverse implication in the proof of
Theorem 5.13(b) can fail, as the following calculation shows.

Use the same loss and probabilities as in Table~\ref{tbl-losses} with
zero initial equity. The asset level is now $a=\rho(X)=27$ and
$b=21.6$. In increasing order of loss take $$
\mathsf Q^*=(0.80,0.10,0.10),\quad
\mathsf R=(0.80,0.15,0.05),\quad
\theta=(0,11/48,37/48).
$$ Then $\delta=(0,4.05,1.35)=Y\cdot\mathsf R$ with
$\mathsf R\in\nabla\rho(Y)$, so (104) holds for all shares. These
payoffs are maximal by their Theorem 5.12(a). For the share
$\lambda_*=Y/X=(0,0.30,0.15)$, however, $H=(0,18.9,22.95)$ and the
excess in Equation~\ref{eq-surplus} is $$
\rho(H)-\mathsf RH=0.05(22.95-18.9)=0.2025.
$$ The example concerns the equivalence asserted in the proof. The
implication from (103) to (104) suffices for the necessary condition in
their Theorem 5.13(b).

\section{Conclusions}\label{sec-end}

A policyholder's premium saving pays for the retained default risk when
the actual payments are valued using a contact for the unlimited
aggregate loss. Requiring the comparison to hold for every share, with
the full premium collected, characterizes exactly those prices. Among
contacts for the capped loss, the comparison for one fuzzy coalition
suffices. Its claim equals the capped aggregate loss, and its shortfall
increases strictly with the aggregate loss above the cap. The excess
cost for that coalition bounds the excess for every other coalition in
proportion to its maximum claim.

For a specified portfolio the insurer can preserve each unit's premium
under arbitrary subdivisions if and only if one contact for the
unlimited loss prices all recoveries. The representation leaves
discretion within genuine ties in the unlimited loss.

On a fixed book the linear and lifted premiums can coincide for every
distortion, as they do when each policy is a constant fraction of $X$.
When the cap merges distinct losses, the linear rule passes the
coalition test for every measurable share precisely when $g$ is linear
on $[0,\mathsf P(X\ge a)]$.

\section*{Appendix. A proof of the product theorem}\label{product-proof}
\addcontentsline{toc}{section}{Appendix. A proof of the product theorem}

We give a proof of ACD, Theorem 4.12, under the continuity assumptions
of Section~\ref{sec-core}. The proof compares the probabilities assigned
by two contacts to the event on which one loss exceeds another. It also
shows when every contact for the product gives the required comparison.

\begin{lemma}[]\protect\hypertarget{lem-comparison}{}\label{lem-comparison}

For $U,V\in L^\infty_+$, let $\mathsf R\in\nabla\rho(U)$ and
$\mathsf Q\in\nabla\rho(V)$. Then $$
\mathsf R(U>V)\ge\mathsf Q(U>V).
$$

\end{lemma}

\begin{proof}
Submodularity of $w$ applied to the upper level sets of $U$ and
$V$, followed by integration, gives $$
\rho(U\vee V)+\rho(U\wedge V)\le\rho(U)+\rho(V).
$$ The upper level sets on the left are the union and intersection of
those on the right. See also Coculescu and Delbaen
(\citeproc{ref-Coculescu2022a}{2022}, Proposition 5.2).

Write $m=U\wedge V$ and $h=(U-V)^+\wedge\varepsilon$ for
$\varepsilon>0$. Apply the lattice inequality first to $U$ and
$m+\varepsilon$. Their minimum is $m+h$ and their maximum is
$U-h+\varepsilon$. Cash additivity cancels $\varepsilon$. Next apply
it to $V$ and $m+h$, whose minimum is $m$ and maximum is $V+h$.
The resulting inequalities are $$
\begin{aligned}
\rho(U-h)+\rho(m+h)&\le\rho(U)+\rho(m),\\
\rho(V+h)+\rho(m)&\le\rho(V)+\rho(m+h).
\end{aligned}
$$ Adding and using the two contact equalities gives $$
\rho(U)+\rho(V)-\mathsf Rh+\mathsf Qh
\le\rho(U-h)+\rho(V+h)\le\rho(U)+\rho(V).
$$ Thus $\mathsf Rh\ge\mathsf Qh$. Divide by $\varepsilon$ and use
bounded convergence as $\varepsilon\downarrow0$.
\end{proof}

The comparison with $(U-V)^+$ in place of $h$ is the
$T$-monotonicity inequality for the subdifferential of a convex
submodular functional (\citeproc{ref-GigliMosconi2015}{Gigli and Mosconi
2015}, eq. (2.4)). Truncation and cash additivity permit comparison on
the strict inequality event itself.

\begin{theorem}[Product
theorem]\protect\hypertarget{thm-product}{}\label{thm-product}

For $B,Z\in L^\infty_+$ there is a single
$\mathsf R\in\nabla\rho(BZ)$ such that $$
\mathsf R(Z>t)\ge\mathsf Q(Z>t)
\qquad\text{for all }t\ge0\text{ and all }\mathsf Q\in\nabla\rho(B).
$$ In particular
$\mathsf RZ\ge\max_{\mathsf Q\in\nabla\rho(B)}\mathsf QZ$. If $B>0$
almost surely, every contact for $BZ$ works.

\end{theorem}

\begin{proof}
Suppose first that $B>0$ almost surely. Apply
Lemma~\ref{lem-comparison} with $U=BZ$ and $V=tB$. Every contact for
$B$ is a contact for $tB$, including at $t=0$. The event
$\{U>V\}$ agrees almost surely with $\{Z>t\}$.

In general let $B_n=B+1/n$. Cash additivity gives
$\nabla\rho(B_n)=\nabla\rho(B)$. Choose
$\mathsf R_n\in\nabla\rho(B_nZ)$ and take a weak cluster point
$\mathsf R$ in $\mathcal S$. All the tail comparisons hold for every
$\mathsf R_n$ and each defines a weakly closed condition, since the
indicator is bounded. Moreover, $$
0\le\rho(BZ)-\mathsf R_n(BZ)\le\|Z\|_\infty/n
$$ by monotonicity and contact at $B_nZ$. Thus $\mathsf R$ is a
contact for $BZ$ satisfying every comparison. Integration over $t$
proves the expectation inequality.
\end{proof}

When $B$ can vanish the choice of contact can be material. On three
equiprobable states take $g(s)=\sqrt{s}$, $B=(1,0,0)$, and
$Z=(1,1,0)$. Then $BZ=B$. Ordering the tied states in the two
possible ways gives contacts assigning $\{Z>0\}$ masses $g(2/3)$ and
$g(1/3)+1-g(2/3)$. The second is smaller and cannot dominate the
first.

\section*{References}\label{references}
\addcontentsline{toc}{section}{References}

\protect\phantomsection\label{refs}

\protect\phantomsection\label{hexagon-provenance}
\textbf{Provenance.} I initiated this work to relate the equilibrium of
Artzner, Coculescu, and Delbaen to the natural allocation John Major and
I described in \emph{Pricing Insurance Risk}. I posed the actuarial
questions, including whether the first layer incurs the largest
overcharge. OpenAI Codex (GPT-6.3 Astra) developed most of the
mathematical arguments, including the proof of the fuzzy core
characterization and the maximum overcharge bound. It constructed and
checked examples and drafted the manuscript. I reviewed the arguments
and revised the exposition.

\end{document}